\documentclass[%
reprint,
superscriptaddress,
amsmath,amssymb,
aps,
pra,
noeprint
]{revtex4-2}

\usepackage[utf8]{inputenc}
\usepackage{textcomp} 
\usepackage{graphicx}
\usepackage[capitalise]{cleveref}
\usepackage[T1]{fontenc}

\usepackage{siunitx}
\DeclareSIUnit{\amperehour}{Ah} 
\DeclareSIUnit{\hartree}{Ha}
\DeclareSIUnit{\molar}{\textsc{m}}
\DeclareSIUnit{\liter}{l}
\DeclareSIUnit{\rpm}{rpm}

\begin{document}

\title{Open-Circuit Voltage Profiles of the Organic Cathode Material Poly(1,4-anthraquinone) Induced by Na, Mg, and Ca Binding}

\author{Laura Femmer}
 \affiliation{Institute for Engineering Thermodynamics, German Aerospace Center (DLR), Wilhelm-Runge-Straße 10, 89081 Ulm, Germany}
 \affiliation{Helmholtz Institute Ulm (HIU), Helmholtzstraße 11, 89081 Ulm, Germany}

\author{Lukas Köbbing}
 \affiliation{Institute for Engineering Thermodynamics, German Aerospace Center (DLR), Wilhelm-Runge-Straße 10, 89081 Ulm, Germany}
 \affiliation{Helmholtz Institute Ulm (HIU), Helmholtzstraße 11, 89081 Ulm, Germany}

\author{Juliane Heitkämper}
 \affiliation{Institute for Engineering Thermodynamics, German Aerospace Center (DLR), Wilhelm-Runge-Straße 10, 89081 Ulm, Germany}
 \affiliation{Helmholtz Institute Ulm (HIU), Helmholtzstraße 11, 89081 Ulm, Germany}

\author{Sibylle Riedel}
 \affiliation{Helmholtz Institute Ulm (HIU), Helmholtzstraße 11, 89081 Ulm, Germany}

\author{Devran~Cay}
 \affiliation{Helmholtz Institute Ulm (HIU), Helmholtzstraße 11, 89081 Ulm, Germany}
 
\author{Zhirong~Zhao-Karger}
 \affiliation{Helmholtz Institute Ulm (HIU), Helmholtzstraße 11, 89081 Ulm, Germany}
 \affiliation{Institute of Nanotechnology, Karlsruhe Institute of Technology (KIT), Hermann-von-Helmholtz-Platz 1, 76344 Eggenstein-Leopoldshafen, Germany}
 
\author{Piotr~de~Silva}
 \affiliation{Department of Energy Conversion and Storage, Technical University of Denmark, Anker Engelunds Vej 301, DK-2800 Kongens Lyngby, Denmark}

\author{Juan Maria García-Lastra}
 \affiliation{Department of Energy Conversion and Storage, Technical University of Denmark, Anker Engelunds Vej 301, DK-2800 Kongens Lyngby, Denmark}
 
\author{Birger Horstmann}
 \email{birger.horstmann@dlr.de}
 \affiliation{Institute for Engineering Thermodynamics, German Aerospace Center (DLR), Wilhelm-Runge-Straße 10, 89081 Ulm, Germany}
 \affiliation{Helmholtz Institute Ulm (HIU), Helmholtzstraße 11, 89081 Ulm, Germany}
 \affiliation{Department of Physics, Ulm University, Albert-Einstein-Allee 11, 89081 Ulm, Germany}

\begin{abstract}

Understanding the relationship between metal-oxygen bonding and the electrochemical behavior of redox-active organic materials is essential for the development of new organic battery chemistries. Here, we investigate the stepwise insertion of Na, Mg, and Ca into poly(1,4-anthraquinone) (P14AQ) using density functional tight binding (DFTB) calculations. We consider all 71 unique P14AQ conformers of a polymer chain with 12 units and systematically insert metal atoms at all available oxygen sites, resulting in more than 29,000 DFTB-optimized structures. Convex hulls of the formation energies provide the thermodynamically relevant insertion states for the calculation of open-circuit voltage (OCV).
The calculated voltage profiles reproduce the main features of the galvanostatic charge and discharge experiments, particularly for Na. For Mg and Ca, the calculations reveal an energetic separation between distinct metal-oxygen bonding motifs, which limits the thermodynamically accessible insertion states and accounts for the lower experimentally observed capacities. The corresponding higher-voltage plateau agrees with the experiment for Ca, while the Mg voltage is slightly shifted. Finite-temperature contributions have only a minor effect on the OCV profiles, with vibrational entropy providing the largest contribution and electronic entropy being negligible.
Overall, our results establish a link between microscopic metal-oxygen bonding preferences and the voltage and capacity evolution during successive metal insertion, while demonstrating the feasibility of OCV calculations that explicitly account for conformational diversity in organic electrode materials.
\end{abstract}

\maketitle

\section{Introduction}

The increasing demand for electrical energy storage necessitates the development of battery chemistries based on abundant and readily available elements \cite{larcherGreenerMoreSustainable2015, greySustainabilitySituMonitoring2017}. Na, Mg, and Ca are promising alternatives to Li due to their higher abundance, while Mg and Ca additionally offer multivalent charge transfer  \cite{liCalciumChemistryNew2025, walterChallengesBenefitsPostlithiumion2020}. However, multivalent ions introduce additional challenges, particularly regarding ion transport and interactions between the ion and the electrode host \cite{ponrouchMultivalentRechargeableBatteries2019, zhao-kargerCalciumtinAlloysAnodes2022}. Therefore, a better understanding of metal-host interactions is important for the development of post-lithium battery systems.

Organic electrode materials offer a versatile platform for investigating and tailoring such interactions due to their structural flexibility, potentially low cost, recyclability, and the abundance of their constituent elements \cite{qinRecentAdvancesDeveloping2020, luProspectsOrganicElectrode2020, sheaOrganicElectrodeMaterials2020}. In addition, loosely packed organic crystal structures can facilitate ion transport, while the electronic delocalization can promote charge redistribution in the structure \cite{xiuCombiningQuinoneBasedCathode2021}.

\begin{figure}
    \centering
    \includegraphics[width=0.3\linewidth]{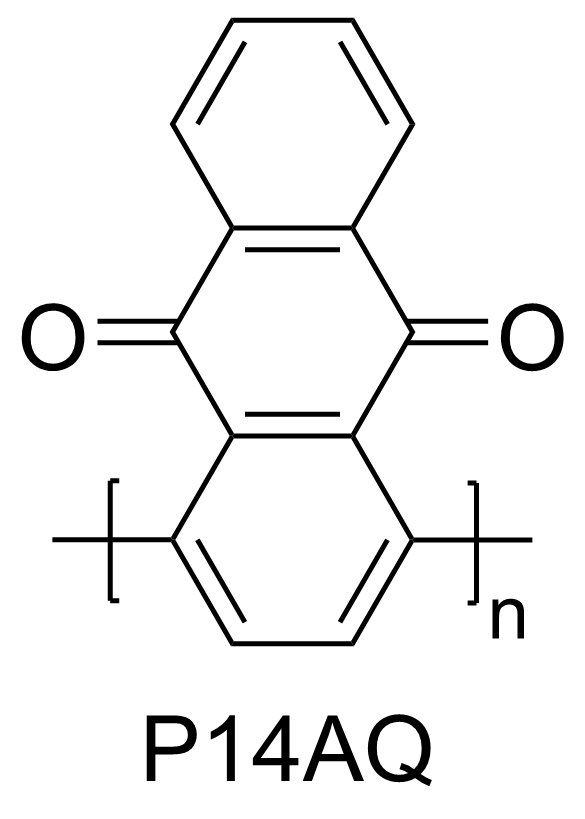}
    \caption{Poly(1,4-anthraquinone).}
    \label{fig:PAQ}
\end{figure}

Among organic electrode materials, quinone-based organic electrode materials are particularly attractive because their carbonyl groups can undergo reversible redox reactions and provide potentially high theoretical capacities \cite{hauplerCarbonylsPowerfulOrganic2015}. Poly(1,4-anthraquinone) (P14AQ), shown in \cref{fig:PAQ}, is a promising candidate and has demonstrated high discharge capacities and good cycling stability compared with other quinone-based materials (P15AQ, PAQS, P26AQ) \cite{songPolyanthraquinoneReliableOrganic2015, panPolyanthraquinoneBasedOrganicCathode2016}. Despite the nearly orthogonal orientation of the anthraquinone units along the polymer backbone, interactions between carbonyl oxygen lone pairs and neighboring $\pi$-systems result in significant electronic coupling and intrachain charge delocalization \cite{fornariUnexpectedlyLargeCouplings2019,zhangPoly14anthraquinoneOrganicElectrode2025}. 
Additionally, electrochemical performance of Na \cite{Paper_ED}, Mg \cite{xiuCombiningQuinoneBasedCathode2021, panPolyanthraquinoneBasedOrganicCathode2016,Paper_ED}, and Ca \cite{zhao-kargerCalciumtinAlloysAnodes2022,riedelMechanicalEngineeringApproach2026,Paper_ED} with a P14AQ cathode has been proven experimentally. This makes P14AQ an interesting system for studying the interaction of different metal ions with an organic electrode framework.

To systematically investigate these materials, atomistic calculations like density functional tight binding (DFTB) give insights into the structural and energetic properties of the materials. DFTB is a semi-empirical quantum-mechanical method that approximates the Kohn-Sham energy of the system by a Taylor expansion \cite{elstnerDensityFunctionalTight2014, seifertCalculationsMoleculesClusters1996} and was already used with anthraquinone (AQ)  \cite{wernerAnalysisOrderingEffects2021, gallmetzerAnthraquinoneItsDerivatives2022} and P14AQ \cite{Paper_ED}.

In a previous study \cite{Paper_ED}, we systematically investigated the full conformational space of P14AQ and the energetics of single metal atom insertion. The P14AQ conformers can exhibit different metal-oxygen bonding motifs and therefore different metal insertion energies. Consequently, considering multiple P14AQ conformers is important when describing the energetics of metal ion insertion. However, single metal atom insertion does not provide a direct connection between the atomistic insertion energetics and the experimentally observable voltage as a function of metal concentration. 

In this study, we extend the previous computational approach by stepwise metal atom insertion, considering all P14AQ conformers with Na, Mg, and Ca. The resulting energetics are used to construct concentration-dependent open-circuit voltage (OCV) profiles, including finite-temperature thermodynamic contributions. We analyze the corresponding metal-oxygen bonding configurations to identify characteristic coordination motifs and their evolution with increasing metal concentration. Finally, we compare the calculated OCV trends with experimentally measured galvanostatic charge and discharge profiles. This provides a direct connection between atomistic insertion energetics, thermodynamic contributions, and the experimentally observable electrochemical response of P14AQ for Na, Mg, and Ca.

\section{Theory-based methods}

We aim to compute OCV profiles of P14AQ for Na, Mg, and Ca atom insertion using periodic DFTB calculations. To account for the structural diversity of P14AQ, we consider all unique conformers at each insertion state, ranging from the pristine material to the fully metal-inserted structures. Subsequently, a convex hull construction is used to identify the thermodynamically stable structures, from which we calculate the equilibrium voltage. 
Here, the terms open-circuit voltage (OCV) and equilibrium voltage are used interchangeably to refer to our computed thermodynamic equilibrium voltage under zero-current conditions. We refer to metal atoms instead of ions as all our calculations are performed charge-neutral.

\subsection{Conformers of P14AQ and automated metal atom insertion}

\begin{figure}
\centering
  \includegraphics[width=0.9\linewidth]{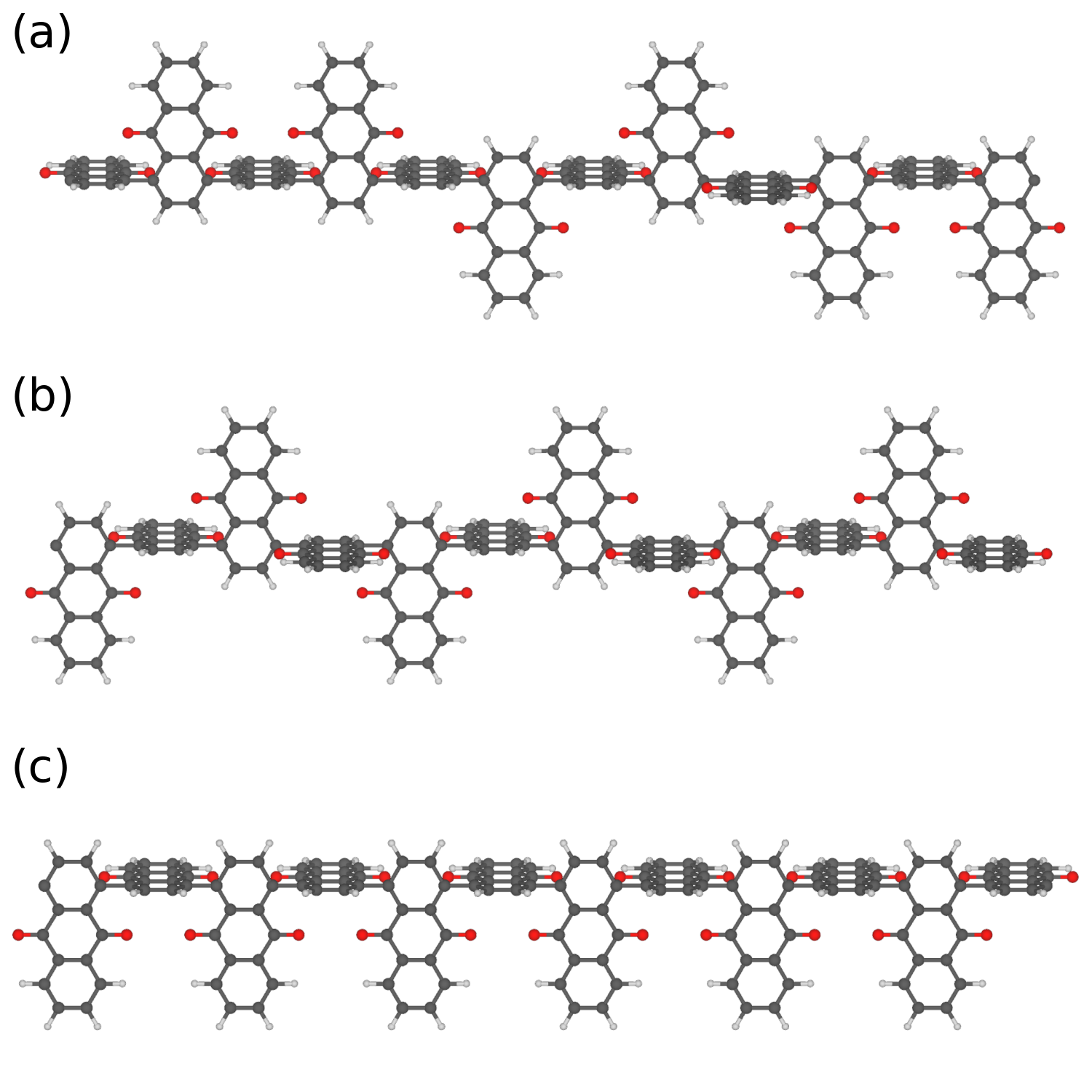}
  \caption{Three examples of conformers of P14AQ. (a) shows an arbitrary exemplary conformer, while (b) and (c) show the two structural extreme cases. In (b), every second AQ unit has the opposite orientation and in (c), every second AQ unit has the same orientation. These structures were visualized with VESTA \cite{mommaVESTA3Threedimensional2011}.} 
  \label{fig:Conformers}
\end{figure}

Conformers are different molecular configurations resulting from rotations around single bonds \cite{rudinElementsPolymerScience2013}. We consider all unique conformers of P14AQ because steric hindrance prevents interconversion between them \cite{Paper_ED}. In this study, the unit cell contains 12 AQ units to capture sufficient variation in the orientations of the AQ units and to insert 12 or 24 metal atoms for divalent and monovalent cations, respectively. This results in 71 unique conformers \cite{Paper_ED}. We show three examples of these unique P14AQ conformers in \cref{fig:Conformers}.

Into these conformers, we automatically insert successively one additional metal atom along the extension of the C=O bond at each oxygen site which is not already bonded to a metal atom, and we remove duplicates with pymatgen StructureMatcher \cite{ongPythonMaterialsGenomics2013, Paper_ED}. As Na is monovalent, a second Na atom is inserted if there is already one Na atom next to two oxygen atoms.

For the pristine material, one metal atom is individually inserted at each oxygen site of the 71 geometry-optimized conformers, resulting in a total of 784 structures. Each structure with one metal atom is subsequently geometry optimized, as described in Section \ref{sec:methods_electronic_structure}. For each conformer, we select the structure with the lowest electronic energy and use it as the starting structure for insertion of the next metal atom. We repeat this procedure iteratively until 12 or 24 metal atoms are incorporated. Consequently, the number of initial conformers remains fixed at 71 for each number of metal atoms, while the individual metal configurations are generated based on the lowest-energy structure obtained in the preceding insertion step.

\subsection{Electronic-structure calculations}
\label{sec:methods_electronic_structure}
For all P14AQ structures containing 0 to 12 or 24 metal atoms, we optimize the geometry using the electronic energy $E_\text{el}$. The geometry optimizations are periodic in one direction corresponding to a single polymer chain. We employ periodic DFTB calculations to avoid chain-end effects and because the experimentally reported average degree of polymerization of P14AQ is 66 \cite{Paper_ED}.

We perform all geometry optimizations using DFTB in the Amsterdam Modeling Suite (AMS) 2025.103 \cite{rugerAMS2025103SCM2025, rugerAMSDFTB20251032025}. For Mg- and Ca-containing structures, we perform a pre-optimization using the universal force field (UFF) \cite{rappeUFFFullPeriodic1992} prior to the DFTB optimization to reduce convergence problems associated with the initial metal positions. The DFTB calculations employ the 3ob-3-1 parameterization \cite{gausParametrizationBenchmarkDFTB32013, luParametrizationDFTB33OB2015, kubillusParameterizationDFTB3Method2015a}, which was developed for organic molecules and has previously been applied to AQ and P14AQ \cite{wernerAnalysisOrderingEffects2021, gallmetzerAnthraquinoneItsDerivatives2022, Paper_ED}. Since this parameter set does not include Li, we could not include it for a broader comparison. For the dispersion correction, we use D3BJ \cite{grimmeConsistentAccurateInitio2010, grimmeEffectDampingFunction2011a}. Since the unit cells contain 12 AQ units and are therefore extended along the periodic chain direction, we restrict the Brillouin-zone sampling to the $\Gamma$-point. For the metal-atom reference calculations, an $8\times8\times8$ $k$-point mesh is employed.

The length of the polymer chain is optimized only in the absence of metal atoms and subsequently kept fixed for all metal-containing structures. This constraint is imposed to prevent the polymer chain from artificially coiling up upon incorporation of multiple metal atoms, which would otherwise introduce conformational changes unrelated to the local metal-oxygen interactions under investigation.

\subsection{Thermodynamic stability}

We use the electronic energies of the optimized $\text{M}_x$P14AQ structures to evaluate their relative stability as a function of the metal content. To remove the contribution arising from the overall change in composition, the energy of each intermediate configuration is referenced to a linear combination of the two end-member structures, P14AQ and $\text{M}_{x_\text{max}}$P14AQ. The formation energy, $E_\text{form}$, is therefore defined as 
\begin{equation}
\begin{split}
    \label{eq:E_form}
    E_\text{form} = &E_\text{el}(\text{M}_x\text{P14AQ}) - \left(1-\frac{x}{x_\text{max}}\right)E_\text{el}(\text{P14AQ}) \\&- \frac{x}{x_\text{max}}E_\text{el}(\text{M}_{x_\text{max}}\text{P14AQ}),
\end{split}
\end{equation}
where $x$ denotes the number of metal atoms M in P14AQ per unit cell, while $x_{{\text{max}}}$ is 12 for Ca and Mg and 24 for Na \cite{vandervenFirstprinciplesInvestigationPhase1998,wolvertonFirstPrinciplesPredictionVacancy1998,urbanComputationalUnderstandingLiion2016}. 

We construct the convex hull of these formation energies for each conformer individually, since the different conformers cannot transform into one another. The convex hull is the smallest convex set containing all data points.
Configurations on the lower convex hull represent the lowest-energy state at their respective compositions, whereas configurations above the hull are higher in energy than a combination of lower-energy states. Accordingly, we only consider configurations on the formation energy convex hull as the relevant equilibrium states for the subsequent voltage calculations.

\subsection{Open-circuit voltage}
\label{sec:OCV_methods}

The equilibrium voltage of a battery cell is determined by the difference in the chemical potential $\mu$ of the metal atom between the cathode and anode,
\begin{equation}
    U = \frac{\mu^\text{cathode}-\mu^\text{anode}}{zF},
\end{equation} 
where $z$ is the number of electrons transferred and $F$ is the Faraday constant \cite{aydinolInitioCalculationIntercalation1997,aydinolInitioStudyLithium1997,urbanComputationalUnderstandingLiion2016, euchnerAtomisticModelingLi2022}. For a finite change in metal loading, the corresponding average voltage is obtained from the corresponding change in Gibbs free energy $\Delta G$, \cite{aydinolInitioCalculationIntercalation1997,aydinolInitioStudyLithium1997,urbanComputationalUnderstandingLiion2016, euchnerAtomisticModelingLi2022}
\begin{equation}
    \bar{U} = -\frac{\Delta G}{zF}.
\end{equation}

For the insertion of metal atoms into P14AQ, the reaction between two consecutive points on the convex hull can be written as
\begin{equation}
    \text{M}_{x_{i-1}}\text{P14AQ} + (x_i -x_{i-1})\text{M} \to \text{M}_{x_i}\text{P14AQ},
\end{equation}
with $x_i$ denoting the number of metal atoms corresponding to the $i$-th point on the convex hull, and $x_{i-1}$ the number at the preceding point on the hull. The average voltage associated with this reaction is then given by
\begin{equation}
    \label{voltage_U_bar}
    \bar{U}_{i} = - \frac{G(\text{M}_{x_i}\text{P14AQ}) - G(\text{M}_{x_{i-1}}\text{P14AQ}) - (x_i -x_{i-1})G(\text{M})}{(x_i -x_{i-1})nF},
\end{equation} 
where $G$ is the Gibbs free energy and $n$ is the charge number of the cation \cite{fornariMolecularModelingOrganic2021, urbanComputationalUnderstandingLiion2016}.

We perform the convex hull construction and voltage calculations separately for each conformer. Subsequently, we sort the voltages $\bar{U}_i$ of all conformers by size and reference them to the state of charge (SOC). We determine the SOC from the cumulative number of inserted metal atoms over all conformers, $N_\text{inserted}$, by
\begin{equation}
    \text{SOC} = \frac{N_\text{inserted}}{N_\text{max}},
\end{equation} 
where $N_\text{max} = x_\text{max} \cdot 71$ is the maximum number of metal atoms which can be inserted across all 71 conformers. Since we remove rotationally equivalent duplicates of the metal-free conformers in the structure generation procedure \cite{Paper_ED}, the conformers are weighted according to their corresponding multiplicities.

The Gibbs free energy $G$ is generally defined as
\begin{equation}
    G = U_\text{int} + pV -TS,
\end{equation} 
with $U_\text{int}$ denoting the internal energy, $p$ the pressure, $V$ the volume, $T$ the temperature, and $S$ the entropy \cite{mortimerPhysicalChemistry2008,suttonFirstPrinciplesAtomisticThermodynamics2020}. 
For the present calculations, we decompose the Gibbs free energy as
\begin{equation}
\label{eq:G}
    G = E_\text{el} + E_\text{ZPE} + E_\text{therm}  - T(S_\text{vib} + S_\text{conf} + S_\text{el}),
\end{equation} 
where $E_\text{el}$ denotes the electronic energy, $E_\text{ZPE}$ the zero-point energy, $E_\text{therm}$ the thermal energy, $S_\text{vib}$ the vibrational entropy, $S_\text{conf}$ the configurational entropy, and $S_\text{el}$ the electronic entropy \cite{demichelisStructureStabilityAluminium2008,suttonFirstPrinciplesAtomisticThermodynamics2020,baekThermodynamicAnalysisInterpretative2022}. The $pV$ contribution is assumed to be constant.

We describe the computation of $S_\text{conf}$ and $S_\text{el}$ in the Supporting Information in Section IA \cite{berlinskyStatisticalMechanicsIntroductory2019,suttonFirstPrinciplesAtomisticThermodynamics2020, vandervenFirstprinciplesInvestigationPhase1998} and IB \cite{kratzerBasicsElectronicStructure2019, mosquera-loisImperfectionsAreNot2023, wolvertonFirstprinciplesTheoryShortrange1995}, respectively.
We obtain the vibrational contributions, $E_\text{ZPE}$, $E_\text{therm}$, and $S_\text{vib}$, from phonon calculations performed with DFTB. For further details see the Supporting Information Section IC \cite{rugerAMS2025103SCM2025,atkinsAtkinsPhysicalChemistry2023,pallikaraHighthroughputPredictionFinitetemperature2024}.

\section{Experimental methods}
\label{sec:exp_methods}
To compare the DFTB-based OCV profiles with experimental data, we use galvanostatic charge-discharge profiles measured at 0.5C in a previous study \cite{Paper_ED}. Since the DFTB calculations describe equilibrium voltages, we additionally perform galvanostatic measurements at a lower rate of 0.1C using the same P14AQ material and experimental setup as reported previously \cite{Paper_ED}. We therefore provide only a brief summary of the experimental procedure here; detailed experimental methods are given in Ref. \cite{Paper_ED}.

We carry out galvanostatic charge-discharge measurements in two-electrode coin cells comprising a P14AQ-based cathode and the respective metal anode. The cathode composite is prepared by combining P14AQ, synthesized via a nickel-mediated polymerization of dichloroanthraquinone, with Ketjenblack as conductive additive and sodium alginate as binder, followed by dispersion in isopropanol and water. We cast the resulting suspension onto an aluminum current collector and let it dry. The resulting electrodes contain approximately 60\% P14AQ by mass.
As metal anodes, we use pellets for Na and a metal foil for Mg and Ca, which we both punch into circular discs \cite{riedelMechanicalEngineeringApproach2026}. The cells are filled with the respective tetrakis(hexafluoroisopropyloxy)borate $\text{[B(hfip)}_4\text{]}$ salt dissolved in dry dimethoxyethane (DME) as electrolyte and assembled using a sandwich separator setup (a Whatman\textsuperscript{\textregistered} glass fiber separator in between two Celgard\textsuperscript{\textregistered} 2325 Trilayer Microporous Membranes). Following assembly, we let the cells rest for $\SI{1}{\hour}$.

In difference to the previous study \cite{Paper_ED}, we conduct galvanostatic charge and discharge experiments with a current of $\SI{26}{\milli\ampere\per \gram}$ (0.1C) instead of $\SI{130}{\milli\ampere\per \gram}$ (0.5C). The cells are cycled using a BioLogic BCS 805 battery cycler within voltage windows of $0.9\mbox{--}\SI{2.9}{\V} \text{ vs. Na/Na}^{+}$, $0.5\mbox{--}\SI{2.5}{\V} \text{ vs. Mg/Mg}^{2+}$, and $1.0\mbox{--}\SI{3.0}{\V} \text{ vs. Ca/Ca}^{2+}$.

\section{Results}

Following our previous study concerning single-metal atom insertion into P14AQ \cite{Paper_ED}, we extend the analysis to successive metal insertion and investigate how the observed bonding motifs affect the resulting OCV profiles. We construct the convex hull of the formation energies as an intermediate step for the OCV calculation, assess finite-temperature contributions, compare the resulting voltage profiles with galvanostatic charge-discharge experiments, and investigate the bonding motifs.

\subsection{Electronic structure and convex hull}
\begin{figure*}
\centering
  \includegraphics[width=\linewidth]{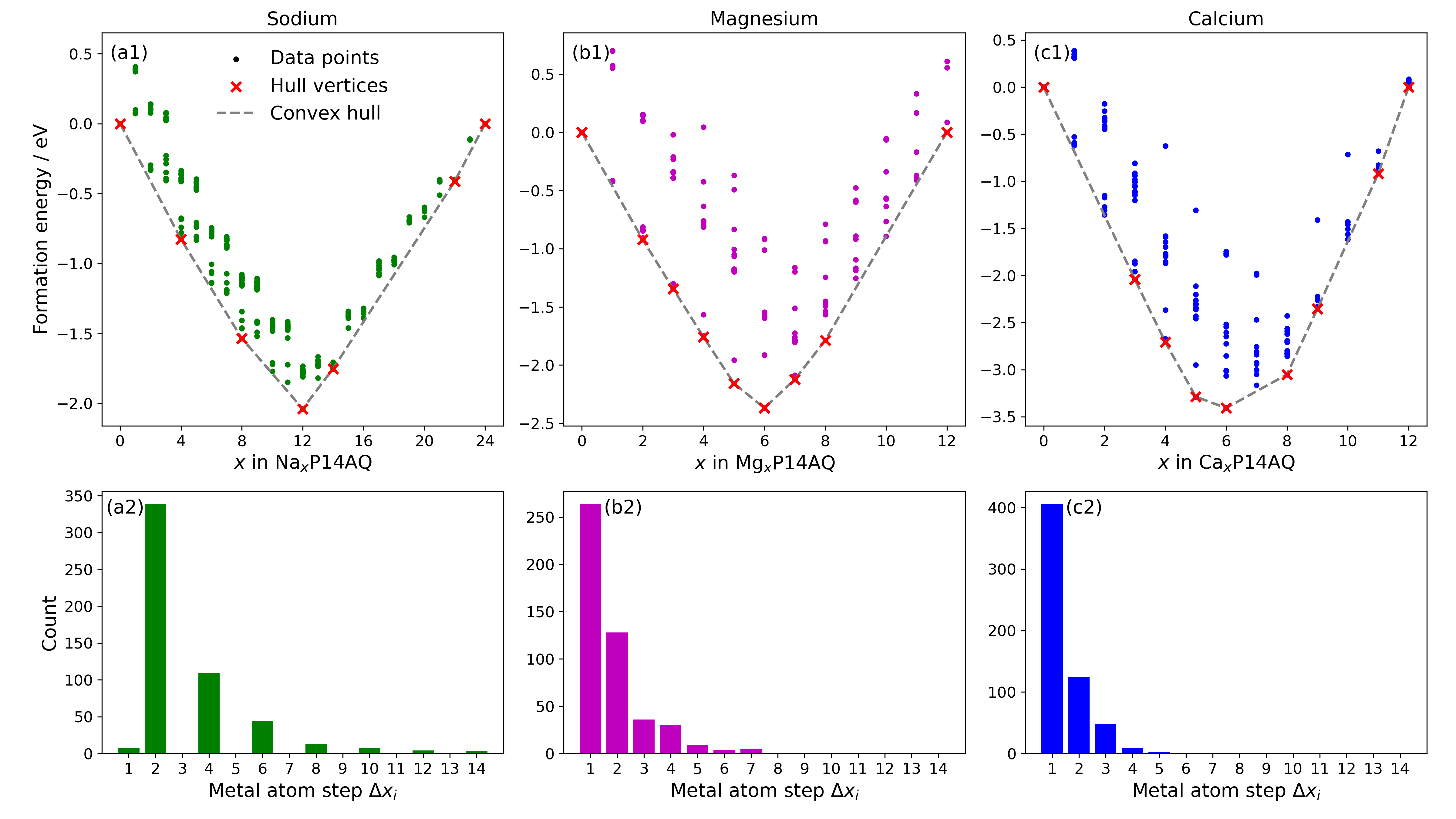}
  \caption{(a1), (b1), and (c1) show all formation energies and the convex hull of the conformer pictured in \cref{fig:Conformers}a for Na, Mg, and Ca, respectively. (a2), (b2), and (c2) depict the numbers of occurrences over all unique conformers for each metal atom step $\Delta x_i = x_i - x_{i-1}$, where $i$ denotes the $i$-th structures on the convex hull.} 
  \label{fig:Convex_hull}
\end{figure*}

To systematically investigate the electrochemical behavior of P14AQ upon metal insertion, we consider all 71~unique conformers of the periodic unit cell containing 12~AQ-units. For each conformer, metal atoms are inserted stepwise at all possible oxygen sites for Na, Mg, and Ca and the geometry is optimized with DFTB as described in Section \ref{sec:methods_electronic_structure}. At each insertion step, the structure with the lowest electronic energy is selected for the subsequent metal insertion. This procedure allows for the insertion of up to 24 Na atoms and 12 Mg or Ca atoms. In total, we generate more than 29,000 structures, 99.8\% of these converge during DFTB geometry optimization.

For each conformer, we calculate the formation energy according to \cref{eq:E_form} and construct the corresponding formation energy convex hull. The convex hull is constructed by connecting the outermost data points to form the smallest convex set containing all data points. Exemplarily, the formation energies and lower convex hull for the conformer shown in \cref{fig:Conformers}a are presented in \cref{fig:Convex_hull}a1-c1 for the Na, Mg, and Ca insertion. We use the vertices of the lower convex hull for the subsequent OCV calculations.

To characterize the metal-insertion steps represented on the convex hull, we determine the step width \mbox{$\Delta x_i = x_i - x_{i-1}$}, where $x_i$ denotes the number of inserted metal atoms in the $i$-th structure on the convex hull. The occurrence of the different step widths across all unique conformers is shown in \cref{fig:Convex_hull}a2-c2. For Ca and Mg, a step width of one metal atom ($\Delta x_i=1$) dominates. In contrast, the Na systems nearly exclusively exhibit even step widths. This behavior is consistent with the odd number of electrons contributed by Na: an odd number of inserted Na atoms results in an energetically unfavorable unpaired electron, whereas even insertion steps preserve an even number of contributed electrons. We verify that additionally accounting for spin polarization has a neglectable influence as discussed in the Supporting Information in Section II \cite{kresseInitioMolecularDynamics1993, kresseInitioMoleculardynamicsSimulation1994, kresseEfficientIterativeSchemes1996,hjorthlarsenAtomicSimulationEnvironment2017, bahnObjectorientedScriptingInterface2002,Paper_ED,perdewGeneralizedGradientApproximation1996,grimmeConsistentAccurateInitio2010, grimmeEffectDampingFunction2011a}.

\subsection{Open-circuit voltage}
\begin{figure}
\centering
  \includegraphics[width=\linewidth]{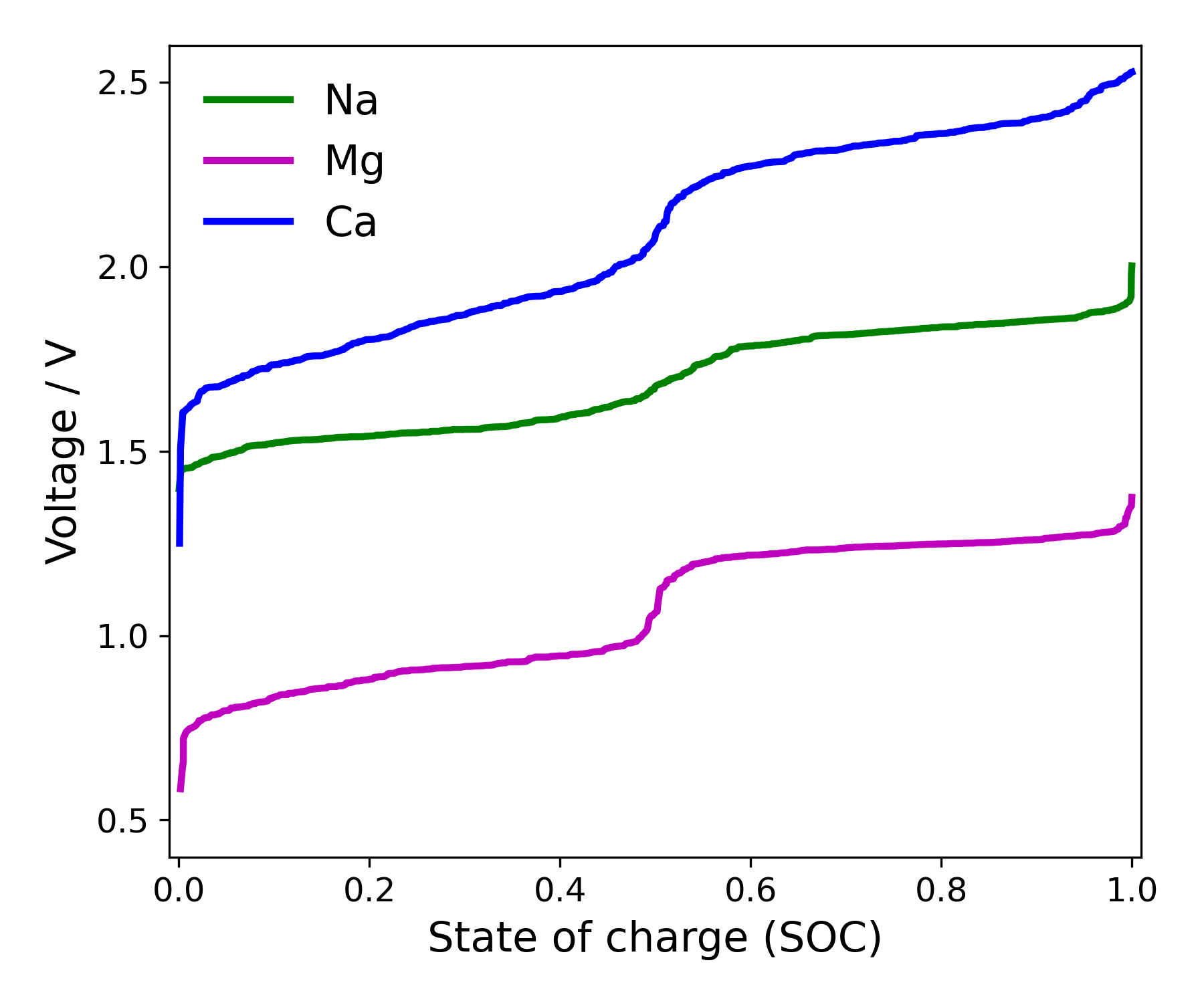}
  \caption{DFTB-based OCV profiles for P14AQ with Na, Mg, and Ca.} 
  \label{fig:U_G}
\end{figure}

Based on the structures identified on the formation energy convex hull, we calculate the corresponding OCV profiles as described in Section~\ref{sec:OCV_methods}. The resulting equilibrium voltage profiles with respect to $\mathrm{M/M^{+/2+}}$ for Na, Mg, and Ca are shown in \cref{fig:U_G}. The calculations include all unique conformers and account for finite-temperature thermodynamic contributions at $\SI{25}{\celsius}$. 

Among the three metals, Ca exhibits the highest equilibrium voltage, followed by Na, while Mg shows the lowest voltage. The voltage profiles of all three metals show two distinct plateaus separated by a voltage drop at approximately $\mathrm{SOC}=0.5$. The voltage difference between the two plateaus is smaller for Na than for Mg and Ca. Moreover, for Na, the voltage transition between the two plateaus is more gradual, whereas Mg and Ca exhibit a more distinct voltage drop. At low SOC values, the voltage also decreases more rapidly for Mg and Ca compared to Na.

\subsection{Finite-temperature thermodynamic contributions}

\begin{figure*}
\centering
  \includegraphics[width=\linewidth]{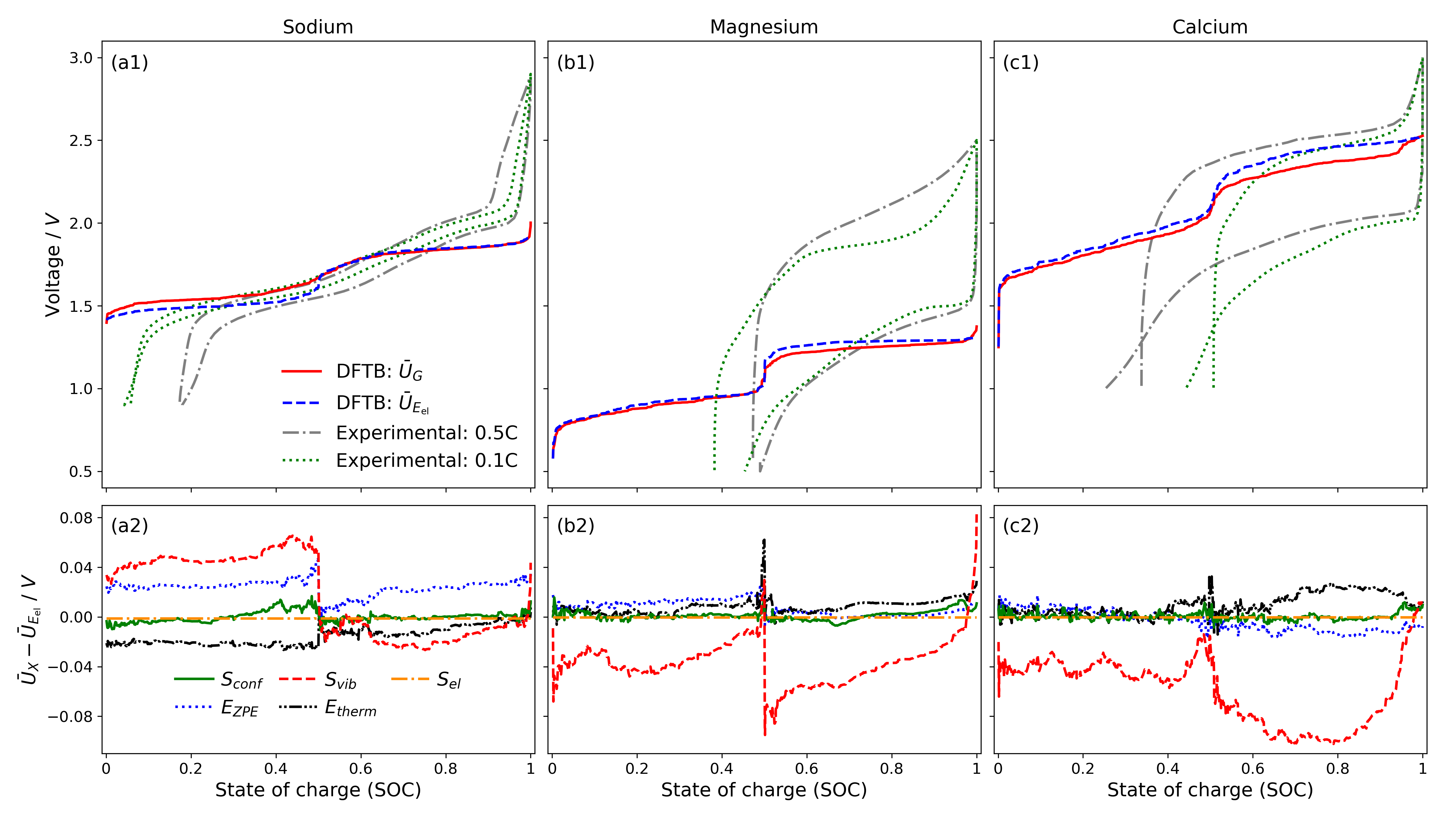}
  \caption{(a1), (b1), and (c1) show the computed OCV profiles using the Gibbs free energy $G$ from \cref{eq:G}, stated as $\bar{U}_G$, and $G\approx E_\text{el}$, denoted by $\bar{U}_{E_\text{el}}$, in comparison to galvanostatic charge and discharge profiles at 0.1C and 0.5C \cite{Paper_ED}. (a2), (b2), and (c2) depict the differences between $\bar{U}_X$ and $\bar{U}_{E_\text{el}}$, where $X$ denotes the contribution of $S_\text{conf}$, $S_\text{vib}$, $S_\text{el}$, $E_\text{ZPE}$, or $E_\text{therm}$. This is shown in (a) for Na, in (b) for Mg, and (c) for Ca.} 
  \label{fig:OCVs}
\end{figure*}

To assess the influence of finite-temperature thermodynamic contributions on the OCV, we compare the voltage profiles obtained from the Gibbs free energy, $\bar{U}_G$, with those based solely on the electronic energy, assuming $G \approx E_\text{el}$. The Gibbs free energy in $\bar{U}_G$ is calculated according to \cref{eq:G}, including the entropy and thermal contributions at $\SI{25}{\celsius}$. The resulting voltage profiles of $\bar{U}_G$ and $\bar{U}_{E_\text{el}}$ are shown in \cref{fig:OCVs}a1-c1. The individual finite-temperature contributions are evaluated as voltage differences, $\bar{U}_X - \bar{U}_{E_\text{el}}$, where $X \in \{S_\text{conf}$, $S_\text{vib}$, $S_\text{el}$, $E_\text{ZPE}$, $E_\text{therm}\}$, which are shown in \cref{fig:OCVs}a2-c2.

Overall, we observe only small deviations between $\bar{U}_G$ and $\bar{U}_{E_\text{el}}$. Among the individual contributions, the vibrational entropy, $S_\text{vib}$, has the largest impact on the voltage, particularly for Mg and Ca. The contributions from the zero-point energy, $E_\text{ZPE}$, and the thermal energy, $E_\text{therm}$, are smaller. For Na, these two contributions partially compensate each other.

Since we only insert an additional metal atom in the lowest electronic-energy structure at each loading, we do not sample the full configurational space. To avoid exhaustive sampling, we approximate the configurational entropy in \cref{fig:OCVs} by the insertion entropy, $S_\text{conf}\approx S_\text{ins}$, as described in the Supporting Information in Section~IA. Its contribution to the voltage is relatively small, particularly compared with that of $S_\text{vib}$. To assess the maximum possible voltage contribution from the configurational entropy, we additionally estimate an upper bound assuming that all configurations are energetically equivalent (Supporting Information Section IA). Using the number of oxygen sites $N_\mathrm{sites}=24$ gives a maximum voltage change of $\Delta \bar{U}_\text{conf, max} = \SI{40.8}{\milli\electronvolt}$ for Mg and Ca and $\Delta \bar{U}_\text{conf, max} = \SI{81.6}{\milli\electronvolt}$ for Na. These values represent an upper bound and overestimate the contribution because metal insertion at different oxygen sites is not energetically equivalent and $N_\text{sites}=24$ applies only to one conformer for divalent metals. Nevertheless, even these upper bound values remain relatively small compared to the absolute voltage values.

The electronic entropy contribution is negligible for P14AQ. The HOMO-LUMO gap (HOMO: Highest Occupied Molecular Orbital, LUMO: Lowest Unoccupied Molecular Orbital) is larger than $\SI{0.38}{\electronvolt}$, corresponding to more than $15 k_\text{B}T$ at $\SI{25}{\celsius}$. Therefore, the resulting contributions to the Gibbs free energy remain below $TS_\text{el} < \SI{0.25}{\milli\electronvolt}$. For the metal reference, the electronic entropy is calculated using the Sommerfeld approximation, given in the Supporting Information in Section IB, resulting in a maximum contribution to $TS_\text{el}$ of $\SI{1.3}{\milli \electronvolt}$.

In conclusion, the finite-temperature thermodynamic contributions to the equilibrium voltage are small, making the voltage profile, based solely on the electronic energy, $\bar{U}_{E_\text{el}}$, already a good approximation. This is consistent with previous computational studies suggesting that finite-temperature thermodynamic contributions often have a relatively minor influence on the voltage profiles of battery electrode materials \cite{linOriginTwoplateauedOneplateaued2020, urbanComputationalUnderstandingLiion2016,kimPerspectiveElectronicStructure2015,cederApplicationFirstprinciplesCalculations1997,euchnerAtomisticModelingLi2022}.

\subsection{Comparison to galvanostatic measurements}

We compare the calculated equilibrium voltage profiles with galvanostatic charge and discharge profiles measured at 0.1C and 0.5C, as described in Section \ref{sec:exp_methods}. The corresponding experimental data is shown together with the calculated voltage profiles in \cref{fig:OCVs}a1-c1. For Ca and Na, the second cycle is shown, while for Mg, the 0.5C data correspond to the tenth cycle and the 0.1C data to the third cycle, which are the cycles with a high gravimetric capacity following activation. Detailed explanation for the cycle selection is given in the Supporting Information in Section III \cite{riedelMechanicalEngineeringApproach2026, zhao-kargerCalciumtinAlloysAnodes2022, Paper_ED}.

For Na, the two voltage plateaus of the DFTB-based OCV profile agree well with the experimental data. However, discrepancies arise at the extreme SOC ranges. At high SOC values ($0.8-1.0$), the experimental voltage is higher, and the voltage drop occurs over a broader SOC range than in the computed voltage profile. These discrepancies may emerge because of experimental overpotentials, which are not considered in the computational model. This is because the experiments are performed with a current (0.1 or 0.5C), whereas the computations describe the equilibrium OCV under zero-current conditions. Additionally, discrepancies may arise from simplifications in the computational model, which considers metal insertion into an isolated polymer chain in vacuum and neglects interchain interactions and electrolyte effects. At low SOC values ($0.0-0.2$), the experimental voltage profiles do not extend to $\text{SOC}=0$, since the theoretical capacity is not fully reached.

The experimental voltage profiles for Mg and Ca reach only around half of the theoretical capacity, corresponding to the upper voltage plateau in the DFTB-based profiles. We explain this difference in Section \ref{sec:bond_types} in terms of the different metal-oxygen bonding motifs formed during metal insertion. For Ca, the upper voltage plateau is in agreement with the experimental voltage range. In contrast, the calculated voltage for Mg is shifted approximately $\SI{0.4}{\volt}$ towards lower voltages relative to the experimental data. Similar deviations between calculated and experimental voltages have been reported for different battery electrode materials, including Mg-based cathodes with both oxide- and sulfide-based chemistries \cite{ruizFirstPrinciplesInvestigationMgMn2O4yFy2025, helmbrechtRevisitingChevrelPhase2022,kimFirstPrinciplesStudyLithium2018,urbanComputationalUnderstandingLiion2016,isaacsPredictionLiIntercalation2020}.

For Na, the charge and discharge profiles at 0.1C and 0.5C show similar voltage profiles, with the 0.1C measurement reaching a higher capacity and exhibiting a smaller voltage hysteresis, as expected for the lower current rate. 
The Mg and Ca galvanostatic measurements, in contrast, exhibit a pronounced voltage hysteresis and overpotential compared with Na. Possible contributions to this behavior include slower reaction kinetics and the stronger solvation of the divalent cations. Their higher charge density can additionally lead to stronger solvation and potentially slower ion transport and solid-state diffusion.

\subsection{Bonding types}
\label{sec:bond_types}

\begin{figure*}
\centering
  \includegraphics[width=\linewidth]{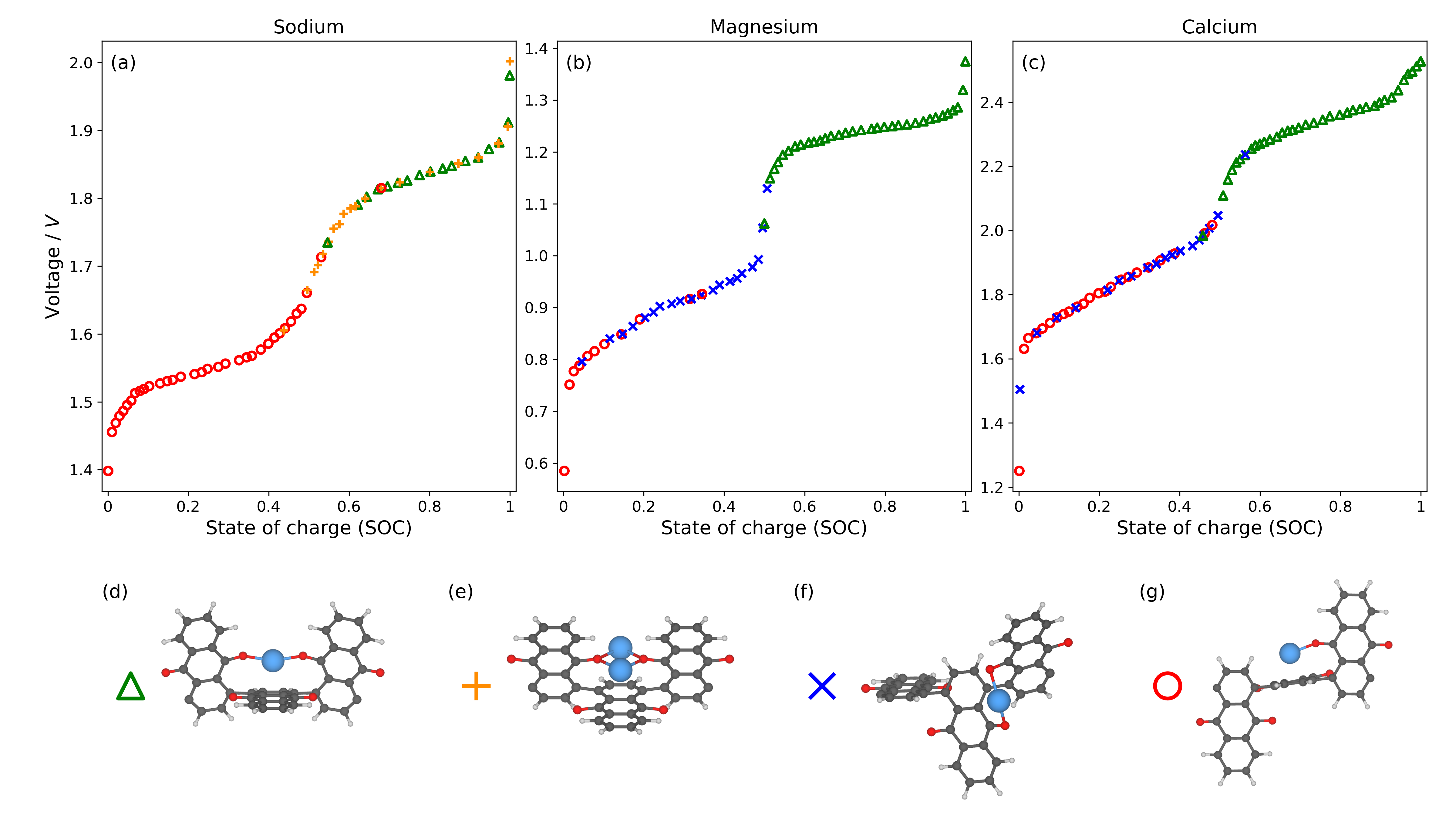}
  \caption{Computed OCV profiles depicting the different bonding types between the metal atom and oxygen atoms. (a), (b), and (c) show the OCV profiles for Na, Mg, and Ca. (d), (e), (f), and (g) show the bonding types corresponding to the markers used in (a), (b), and (c). Every 10th entry is shown and additionally the first and last entry of each bonding type. For the molecule visualizations, we utilized VESTA \cite{mommaVESTA3Threedimensional2011}.} 
  \label{fig:OCV_bonds}
\end{figure*}

To understand the origin of the different accessible capacities of Mg and Ca in comparison to Na, we relate the voltage profiles to the metal-oxygen bonding motifs. The calculated OCV profiles with markers indicating the different metal-oxygen bonding motifs are shown in \cref{fig:OCV_bonds}. The higher-voltage plateau corresponds to structures in which a metal atom coordinates to two oxygen atoms belonging to AQ units that are separated by one AQ unit (\cref{fig:OCV_bonds}d). For Na, a second metal atom can additionally coordinate between these two oxygen atoms, since it is monovalent (\cref{fig:OCV_bonds}e). The lower voltage plateau is associated with single metal-oxygen bonds (\cref{fig:OCV_bonds}g) and, for Mg and Ca, with structures in which two oxygen atoms belonging to adjacent AQ units coordinate to the same metal atom (\cref{fig:OCV_bonds}f).

For Na, experimentally all observed bonding motifs on both voltage plateaus are possible and the theoretical capacity is experimentally almost reached.
For Mg and Ca, the energy difference between structures containing two metal-oxygen bonds with one AQ unit between them and the other bonding motifs is too large for the lower voltage plateau to be reached \cite{Paper_ED}. This difference is also visible in \cref{fig:U_G}, where the voltage drop between the plateaus is larger for Mg and Ca and the transition is smoother for Na. When only the higher-voltage plateau of the DFTB-based OCV profiles is considered for Mg and Ca, the calculated voltage profiles and capacities are in good agreement with the experimental data shown in \cref{fig:OCVs}b and c. This is consistent with the metal-oxygen bonding behavior previously observed for single metal atom insertion into P14AQ \cite{Paper_ED}, indicating that the bonding preferences identified at low metal loading persist upon successive metal insertion. Therefore, we conclude that the lower-voltage plateau is experimentally not reachable for Mg and Ca, explaining the lower capacities.

\section{Conclusion}

We have demonstrated a DFTB-based approach for calculating OCV profiles of P14AQ by constructing convex hulls of the formation energies and using the corresponding lower hull vertices for the OCV calculation. The approach considers all 71 unique conformers of P14AQ in the 12-AQ unit cell and stepwise metal insertion for Na, Mg, and Ca at all available oxygen sites. This establishes a link between the metal-oxygen bonding preferences identified at the atomic level and the voltage and capacity characteristics observed upon successive metal insertion.

In the calculated OCV profiles, Ca exhibits the highest equilibrium voltage, followed by Na and Mg. All three systems show two distinct voltage plateaus. While Na exhibits a more gradual transition between the plateaus, Mg and Ca show a more pronounced voltage drop.

Including zero-point energy, thermal energy, and vibrational, configurational, and electronic entropy results in only small changes to the calculated equilibrium voltage profiles. Among these contributions, the vibrational entropy has the largest impact, particularly for Mg and Ca, whereas the electronic entropy contribution is negligible.

Comparison of the DFTB-based OCV profiles with galvanostatic charge and discharge measurements shows good agreement between the calculated and experimental voltage profiles for Na. For Mg and Ca, the analysis confirms the preferential bonding to two oxygen atoms from AQ units with one AQ unit in between, consistent with previous single metal atom insertion results \cite{Paper_ED}. The corresponding higher-voltage plateau agrees with the experimental voltage for Ca, while for Mg the calculated voltage is slightly shifted towards lower voltages relative to the experiment, despite the agreement in capacity.

Overall, we have demonstrated the feasibility of calculating OCV profiles of an organic polymer while accounting for its conformational diversity. The use of a comparatively large unit cell enables the description of up to 12 divalent or 24 monovalent metal atoms and provides access to the voltage evolution over a broad range of metal insertion. The comparison of simulations with experimental measurements elucidates which bonding motifs between the different metals and P14AQ are favorable and possible. The gained insights can help in designing improved organic electrodes for future batteries.

\section{Author Contributions}

Laura Femmer, Lukas Köbbing, Juliane Heitkämper, and Birger Horstmann conceptualized, developed and performed the theoretical investigation including the quantum mechanical calculations, the calculation of the voltages and finite-temperature thermodynamic contributions, and the comparison between the theoretical and experimental results.

Piotr de Silva and Juan Maria García-Lastra supervised the quantum mechanical calculations.

Sibylle Riedel, Devran Cay, and Zhirong Zhao-Karger synthesized the P14AQ and the four electrolyte salts and performed the galvanostatic measurements of the metal-P14AQ cells.

\textbf{Laura Femmer:} Conceptualization, Methodology, Software, Validation, Formal analysis, Investigation, Data Curation, Writing - Original Draft, Visualization. 
\textbf{Lukas Köbbing:} Conceptualization, Methodology, Validation, Writing - Review \& Editing, Supervision. 
\textbf{Juliane Heitkämper:} Conceptualization, Methodology, Validation, Writing - Review \& Editing, Supervision. 
\textbf{Sibylle Riedel:} Methodology, Investigation, Data Curation, Writing – Review, Supervision.
\textbf{Devran Cay:} Investigation.
\textbf{Zhirong Zhao-Karger:} Conceptualization, Resources, Writing - Review, Supervision, Funding acquisition.
\textbf{Piotr de Silva:} Methodology, Validation, Writing – Review, Supervision.
\textbf{Juan Maria García-Lastra:} Methodology, Validation, Writing – Review, Supervision.
\textbf{Birger Horstmann:} Conceptualization, Resources, Writing - Review, Supervision, Project administration, Funding acquisition.

\section{Acknowledgments}
This study was funded by the Federal Ministry of Research, Technology and Space of Germany (Bundesministerium für Forschung, Technologie und Raumfahrt, BMFTR) via the project "CaCaO" (03XPB035A and 03XPB035B). Furthermore, we received funding from the German Research Foundation (Deutsche Forschungsgemeinschaft, DFG) under project ID 390874152 (POLiS Cluster of Excellence). We acknowledge support by the state of Baden-Württemberg through bwHPC and the German Research Foundation (DFG) through grant no INST 40/575-1 FUGG (JUSTUS 2 cluster). This work contributes to the research performed at CELEST (Center for Electrochemical Energy Storage Ulm-Karlsruhe).\\

\bibliographystyle{apsrev4-2}
\bibliography{bibliography}

\end{document}